\documentclass[]{pasj02}
\usepackage[switch,mathlines]{lineno}
\usepackage{graphicx}

\jyear{2026}
\Received{}
\Accepted{}

\begin{document}

\title{XRISM reveals line-of-sight sloshing of the intracluster medium
around the cool core at rest in the Ophiuchus galaxy cluster}

\author{
 Yutaka \textsc{Fujita},\altaffilmark{1}\altemailmark\email{y-fujita@tmu.ac.jp}
 Yuki \textsc{Omiya},\altaffilmark{2}
 Kotaro \textsc{Fukushima},\altaffilmark{3}
 Kosuke \textsc{Sato},\altaffilmark{4}
 Yasushi \textsc{Fukazawa},\altaffilmark{5}
 and
 Kazuhiro \textsc{Nakazawa}\altaffilmark{6,7}
}
\altaffiltext{1}{Department of Physics, Graduate School of Science, Tokyo Metropolitan University, 1-1 Minami-Osawa, Hachioji-shi, Tokyo 192-0397, Japan}
\altaffiltext{2}{Institute of Space and Astronautical Science, JAXA, 3-1-1 Yoshinodai, Chuo-ku, Sagamihara, Kanagawa 252-5210, Japan}
\altaffiltext{3}{Department of Physics, Tokyo University of Science, 1-3 Kagurazaka, Shinjuku-ku, Tokyo 162-8601, Japan}
\altaffiltext{4}{Department of Astrophysics and Atmospheric Sciences, Kyoto Sangyo University, Motoyama, Kamigamo, Kita-ku, Kyoto, Kyoto 603-8555, Japan}
\altaffiltext{5}{Department of Physical Science, Hiroshima University, 1-3-1 Kagamiyama, Higashi-Hiroshima, Hiroshima 739-8526, Japan}
\altaffiltext{6}{Graduate School of Science, Nagoya University, Aichi 464-8602, Japan}
\altaffiltext{7}{Kobayashi-Maskawa Institute for the Origin of Particles and the Universe (KMI), Furo-cho, Chikusa-ku, Nagoya, Aichi 464-8601, Japan}


\maketitle

\begin{abstract}
We present XRISM Resolve observations of the Ophiuchus galaxy cluster
covering the cool core and the surrounding intracluster medium (ICM)
out to $\sim 160$~kpc, combining a new north-western pointing with the
central and south-eastern pointings. We fitted the spectra of seven
regions simultaneously, taking spatial-spectral mixing into account. The cool core
($kT = 5.76^{+0.13}_{-0.11}$~keV, $Z = 0.74 \pm 0.02\:Z_\odot$) is at
rest with respect to the brightest cluster galaxy (BCG), with a bulk
velocity of $+3^{+5}_{-4}$~km~s$^{-1}$. In contrast, the gas in all the
surrounding regions is blueshifted by 50--210~km~s$^{-1}$, and the
blueshift increases outward, reaching $\sim -200$~km~s$^{-1}$ at
$\sim 90$~kpc in the west and south. This indicates that the ICM is
sloshing along the line of sight, while the core gas stays at the
bottom of the gravitational potential. The ram pressure of the outer
flow can move the core gas only by several tens of kilometres per second, and,
unlike in the Centaurus cluster, the nearly stationary BCG cannot
drive the core either. The northern
region shows a higher abundance and a larger velocity dispersion,
suggesting that core gas is being carried away. The velocity
difference of $\sim 200$~km~s$^{-1}$ across the southern cold front
implies Kelvin--Helmholtz growth times of $\sim 10$~Myr, and the
disturbed appearance of the front requires a viscosity well below the
Spitzer value.
\end{abstract}


\section{Introduction}\label{sec:intro}

Cool cores of galaxy clusters are often disturbed by minor mergers.
When a subcluster passes near the cluster centre, the low-entropy gas
in the core is displaced from the bottom of the gravitational
potential and starts to oscillate, a process called sloshing
\citep{2001ApJ...562L.153M,2006ApJ...650..102A}. Sloshing produces spiral-shaped
contact discontinuities, or cold fronts, in the X-ray images, mixes
the gas of different entropies, and may help to prevent the
development of cooling flows \citep{2004ApJ...612L...9F,2010ApJ...717..908Z,2026ApJ..1008..169F}. The shear
flows along cold fronts can also be used as a probe of the transport
properties of the intracluster medium (ICM), such as the viscosity
and the magnetic field, because they are expected to be subject to
Kelvin--Helmholtz (KH) instabilities
\citep{2001ApJ...549L..47V,2013ApJ...764...60R,2016JPlPh..82c5301Z,2021MNRAS.504.2800I}. Before the X-Ray Imaging and Spectroscopy Mission (XRISM;
\cite{2025PASJ...77S...1T}), the velocities of the ICM had been measured directly with X-ray CCDs and
gratings, for example, the line widths with the XMM-Newton Reflection
Grating Spectrometer \citep{2010MNRAS.402..127S} and the bulk motions
from the shifts of the Fe K lines with Suzaku \citep{2014ApJ...782...38T},
Chandra \citep{2015ApJ...809...27L}, and XMM-Newton with a calibrated
energy scale \citep{2020A&A...633A..42S,2023MNRAS.522.2325G}; the last
of these includes the Ophiuchus cluster. However, because of the
limited energy resolution of the CCDs ($\sim 100$~eV) and the
uncertainties in the energy scale, only velocity differences of
several hundred kilometres per second could be detected, and the motions of the
sloshing gas were mostly inferred indirectly from the morphology of
the cold fronts and from simulations
\citep{2006ApJ...650..102A,2007PhR...443....1M,2011MNRAS.413.2057R,2016JPlPh..82c5301Z}.

The Resolve microcalorimeter on board XRISM has changed this
situation. It has measured the bulk velocities and velocity
dispersions of the ICM in the cores of several clusters through the
Doppler shift and broadening of the Fe lines. In the Centaurus
cluster, the gas in the sloshing core moves at 130--310~km~s$^{-1}$
relative to the brightest cluster galaxy (BCG)
\citep{2025Natur.638..365X}. In Abell~3667, the velocity difference across a
cold front has been measured directly \citep{2026ApJ...996L..15O}.

The Ophiuchus cluster ($z = 0.0296$; \cite{2015A&A...583A.124D}) is one of the
brightest clusters in the X-ray sky. It has a truncated cool core:
the temperature increases from $\sim 1$~keV at the centre to
$\sim 9$~keV at $r \sim 30$~kpc \citep{2008PASJ...60.1133F,2010MNRAS.405.1624M,2016MNRAS.460.2752W}. Deep
Chandra observations revealed multiple cold fronts produced by
sloshing, as well as signs of Rayleigh--Taylor and KH instabilities
\citep{2016MNRAS.460.2752W}. The X-ray peak is offset from the BCG by
$\sim 2$~kpc \citep{2010MNRAS.405.1624M,2012MNRAS.421.3409H}, and the cooling gas is
displaced from the central active galactic nucleus (AGN). Such a
displacement of the densest gas by sloshing can reduce the efficiency
of AGN heating \citep{2026ApJ..1008..169F}. Radio
observations, on the other hand, revealed a fossil radio bubble
south-east of the core, which may be the remnant of one of the most
powerful AGN outbursts known \citep{2020ApJ...891....1G}.

In \citet{2025PASJ...77S.270F} (hereafter Paper I), we reported the first
XRISM observation of the core of the Ophiuchus cluster. Despite the
cold fronts, the gas within $\sim 25$~kpc of the centre is nearly at
rest with respect to the BCG ($|v_{\rm bulk}| = 8 \pm
7$~km~s$^{-1}$), while the surrounding gas moves moderately
($|v_{\rm bulk}| = 104 \pm 7$~km~s$^{-1}$). We suggested that the
sloshing motion might be approaching a turning point, or that the gas
might be moving nearly in the plane of the sky. Recently,
\citet{2026arXiv260414292R} analysed another XRISM pointing south-east of the core
and found an increase of the velocity dispersion and a blueshift
towards the wake of the large radio bubble, which they interpreted as
an updraft beneath the rising bubble.

In this paper, we combine the central pointing of Paper I, the
south-eastern pointing, and our new north-western pointing, and map
the velocity structure of the ICM out to $\sim 160$~kpc from the
centre. The extended coverage allows us to distinguish the motion of
the core from that of the surrounding ICM, to compare the velocity
field with the cold fronts and the radio bubble, and to discuss the
dynamics of the sloshing quantitatively.

We adopt the same cosmological parameters as Paper I
($\Omega_0 = 0.3$, $\Omega_\Lambda = 0.7$, and $h = 0.7$), for which
\timeform{1'} corresponds to 35.6~kpc at $z = 0.0296$. The BCG is
2MASX J17122774$-$2322108 at $cz = 8844$~km~s$^{-1}$ ($z_{\rm BCG} =
0.0295$; \cite{2015A&A...583A.124D}). We use the proto-solar abundance table
of \citet{2009LanB...4B..712L}. Errors are $1\sigma$ statistical
uncertainties unless otherwise stated.

\section{Observations and data reduction}\label{sec:obs}

\begin{figure*}
 \begin{center}
  \includegraphics[width=14cm]{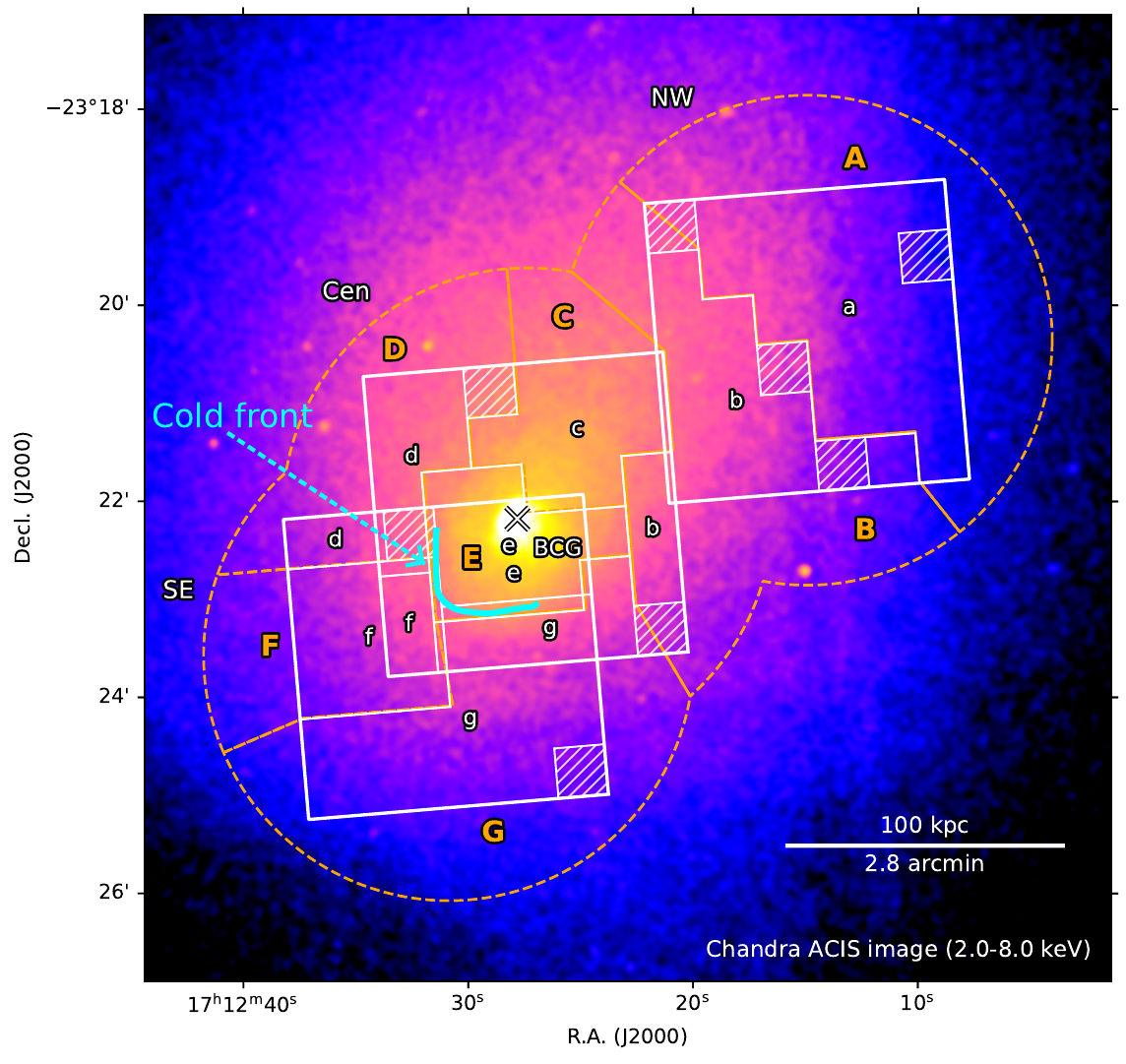}
 \end{center}
\caption{Chandra image of the Ophiuchus cluster with the XRISM
analysis regions. The image is the 2--8~keV background-subtracted
Chandra image. The squares show the Resolve fields of view of the NW,
Cen, and SE pointings. The detector regions (a--g, white letters) are
shown by the pixel boundaries, and the hatched pixels are not used in
the analysis. The orange dashed lines show the sky regions (A--G,
orange letters) used to calculate the ARFs. The cross shows the BCG,
and the cyan line indicates the southern cold front.
{Alt text: X-ray image of the cluster core overlaid with three square
detector fields, seven detector regions, and seven sky regions.}
}\label{fig:image}
\end{figure*}

We used five Resolve observations at three pointings, which we refer
to as NW, Cen, and SE (table~\ref{tab:obs} and figure~\ref{fig:image}).
The Cen pointing is the observation analysed in Paper I. The NW
pointing was observed three times (NW1, NW2, and NW3) at the same
position and roll angle. The SE pointing is the observation analysed
by \citet{2026arXiv260414292R}. During all the observations, the gate valve
of Resolve's dewar was closed, which limits the useful energy band to
$\gtrsim 1.7$~keV.

The data were processed with HEASoft version 6.37.1 and the
calibration database (CALDB) version 13.
For the NW observations, the energy-scale gain-drift corrections from
the filter-wheel $^{55}$Fe calibration source were missing for
several pixels in the standard products. Following the recommendation
of the Resolve instrument team, we reprocessed these data with
\texttt{xapipeline}, reducing the minimum number of events required
for each calibration spectrum (\texttt{minevent=190}), which recovered
the gain history of the whole array. In addition to the standard
screening, we applied the screening criteria recommended for
extended sources, using the pulse invariant (PI $\geq 600$), the rise
time, and the status flags of the events. We used only the
high-resolution primary (Hp) grade events.

As in Paper I, we excluded the calibration pixel 12 and pixel 27,
which shows an irregular variation of the energy scale that is hard
to track with the current gain-monitoring procedure, from all the
observations. For the NW observations, performed
in Cycle 3, we also excluded pixels 0 and 24. The energy resolution of
pixel 24 in Cycle 3 is significantly poorer than the previously
measured in-flight value of better than 4.5~eV, and pixel 0 has shown
telegraph noise and a degraded resolution of $\sim 25$~eV since 2026
August 8. We confirmed that removing pixel 24 changes the parameters
of the affected region (region A) by much less than the statistical
errors (e.g., by $-0.04$~keV in temperature and $-2$~km~s$^{-1}$ in
velocity).

Redistribution matrix files (RMFs) were generated with
\texttt{rslmkrmf} using the ``L'' size option. The non-X-ray
background (NXB) spectrum of each detector region was generated with
\texttt{rslnxbgen} from the Resolve NXB database, sorted by the
cut-off rigidity in the same way as the source events. The NXB count
rate is $\lesssim 4\%$ of the source rate even in the outermost
region, and the NXB has little impact on the results. The cosmic
X-ray background is even fainter ($\lesssim 1\%$ of the source rate)
because of the high surface brightness of the cluster, and we
neglected it. The ancillary
response files (ARFs) were calculated with \texttt{xaarfgen} by
ray-tracing simulations. As the input brightness distribution, we
used a background-subtracted 2--8~keV image created from the archival
Chandra observations of the cluster, which was
divided into the sky regions defined in section~\ref{sec:regions}.
For each detector region, we thus obtained the ARF for the photons
coming from each sky region. The spectra, RMFs, and ARFs of NW1--NW3
were not combined; we used them separately in the spectral fitting
(section~\ref{sec:model}). The line-of-sight velocities were
corrected to the barycentre of the Solar System. The barycentric
corrections, which depend on the observation date, range from
$-29.6$ to $+28.0$~km~s$^{-1}$ (table~\ref{tab:obs}). Because the
corrections for the NW pointing and for the Cen and SE pointings have
opposite signs and differ by $\sim 55$~km~s$^{-1}$, applying them
is essential for comparing the velocities among the pointings.

\begin{table*}
  \tbl{XRISM Resolve observations of the Ophiuchus cluster.}{%
  \begin{tabular}[t]{lccccccc}
      \hline
      Name & ObsID & Date & RA$_{\rm nom}$ & Dec$_{\rm nom}$ & Roll & Exposure$^{*}$ & $v_{\rm bary}$$^{\dag}$ \\
           &       &      & (deg) & (deg) & (deg) & (ks) & (km~s$^{-1}$) \\
      \hline
      SE  & 201117010 & 2025 Mar 28--31     & 258.1286 & $-23.3929$ &  94.8 & 116.6 & $+28.0$ \\
      Cen & 201006010 & 2025 Mar 31--Apr 6  & 258.1140 & $-23.3686$ &  94.8 & 217.1 & $+26.5$ \\
      NW1 & 203008010 & 2026 Sep 7--8       & 258.0622 & $-23.3393$ & 274.8 & 43.6  & $-29.6$ \\
      NW2 & 203008020 & 2026 Sep 21         & 258.0622 & $-23.3393$ & 274.8 & 21.5  & $-28.8$ \\
      NW3 & 203008030 & 2026 Oct 5--6       & 258.0622 & $-23.3393$ & 274.8 & 35.1  & $-26.9$ \\
      \hline
    \end{tabular}}\label{tab:obs}
\begin{tabnote}
$^{*}$ Exposure time after screening.  \\
$^{\dag}$ Barycentric correction applied to the line-of-sight velocities.
\end{tabnote}
\end{table*}

\section{Spectral analysis}\label{sec:analysis}

\subsection{Definition of the regions}\label{sec:regions}

First, we created maps of the temperature, abundance, velocity
dispersion, and line-of-sight velocity through a pixel-by-pixel spectral
analysis of each pointing, in the same way as figure~2 of Paper I
(figure~\ref{fig:pixmap} in Appendix~\ref{app:pixmap}). Based on these
maps, we grouped neighbouring pixels with similar velocity
dispersions and bulk velocities into seven detector regions, a--g
(figure~\ref{fig:image}). Region e consists of the central nine pixels
of the Cen pointing, which contain the cool core. Regions b and d--g
extend over two pointings, and the parts in different pointings are
denoted, for example, by bNW and bCen. In total, we used 16 spectra:
a and bNW for each of NW1--NW3, bCen, c, dCen, e, fCen, and gCen for
Cen, and dSE, eSE, fSE, and gSE for SE.

Because the point spread function (PSF) of the X-ray mirror is
relatively large ($\sim$\timeform{1.3'} in half-power diameter), a
substantial fraction of the photons detected in a region come from
the sky outside that region. We therefore defined the corresponding
sky regions, A--G, to be somewhat larger than the detector regions
(figure~\ref{fig:image}), and accounted for the spatial-spectral
mixing (SSM) by fitting all 16 spectra simultaneously with the ARFs
described in section~\ref{sec:obs}. The approximate projected
distances of the sky regions from the X-ray peak are $\sim 160$~kpc
(A, north-west), $\sim 85$~kpc (B, west), $\sim 50$~kpc (C, north),
$\sim 60$~kpc (D, north-east to east), $\sim 85$~kpc (F, south-east),
and $\sim 85$~kpc (G, south). Region E contains the cool core.

\subsection{Spectral model}\label{sec:model}

Each sky region was modelled with a thermal plasma model
(\texttt{bapec}) absorbed by the Galactic photoelectric absorption
(\texttt{phabs}), with the hydrogen column density fixed at
$N_{\rm H} = 1.9 \times 10^{21}$~cm$^{-2}$ \citep{2016A&A...594A.116H}. The
temperature ($kT$), abundance ($Z$), redshift, velocity dispersion
($\sigma_v$), and normalization of each sky region were free, giving
35 free parameters in total. The barycentric correction for each
observation (table~\ref{tab:obs}) was applied with the \texttt{vashift}
model. We fitted
the spectra in the 2--9~keV band with Xspec v12 \citep{1996ASPC..101...17A}
using C-statistics \citep{1979ApJ...228..939C}. The bulk velocity relative to the
BCG is
\begin{equation}
 v_{\rm bulk} = c \, \frac{z - z_{\rm BCG}}{1 + z_{\rm BCG}} ,
\end{equation}
where $z$ is the redshift of the ICM; positive values indicate
recession. The errors were calculated with the \texttt{error} command
of Xspec.

\section{Results}\label{sec:results}

\begin{figure*}
 \begin{center}
  \includegraphics[width=15cm]{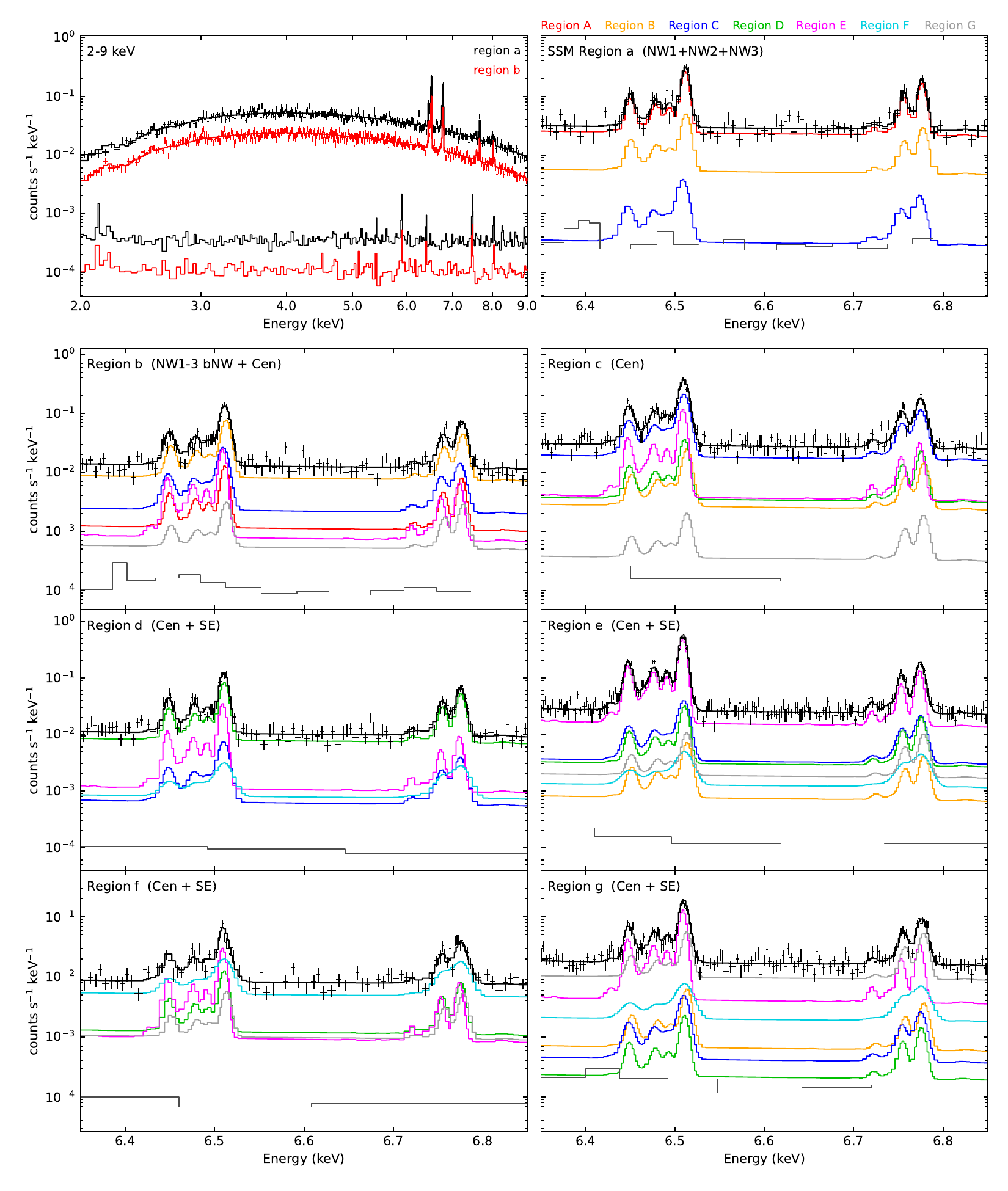}
 \end{center}
\caption{Resolve spectra and the best-fitting SSM model. Top left:
broad-band (2--9~keV) spectra of detector regions a (black) and b
(red) with the models and the NXB. Other panels: spectra of detector
regions a--g around the Fe K lines. The black lines show the total
models, and the coloured lines show the contributions from sky
regions A (red), B (orange), C (blue), D (green), E (magenta), F
(cyan), and G (grey). The grey thin lines show the NXB. The spectra
of the same detector region taken in different observations are
summed for display.
{Alt text: Eight panels of X-ray spectra with model curves; one
broad-band panel and seven panels zooming in on the iron lines.}
}\label{fig:spec}
\end{figure*}

\begin{figure*}
 \begin{center}
  \includegraphics[width=15cm]{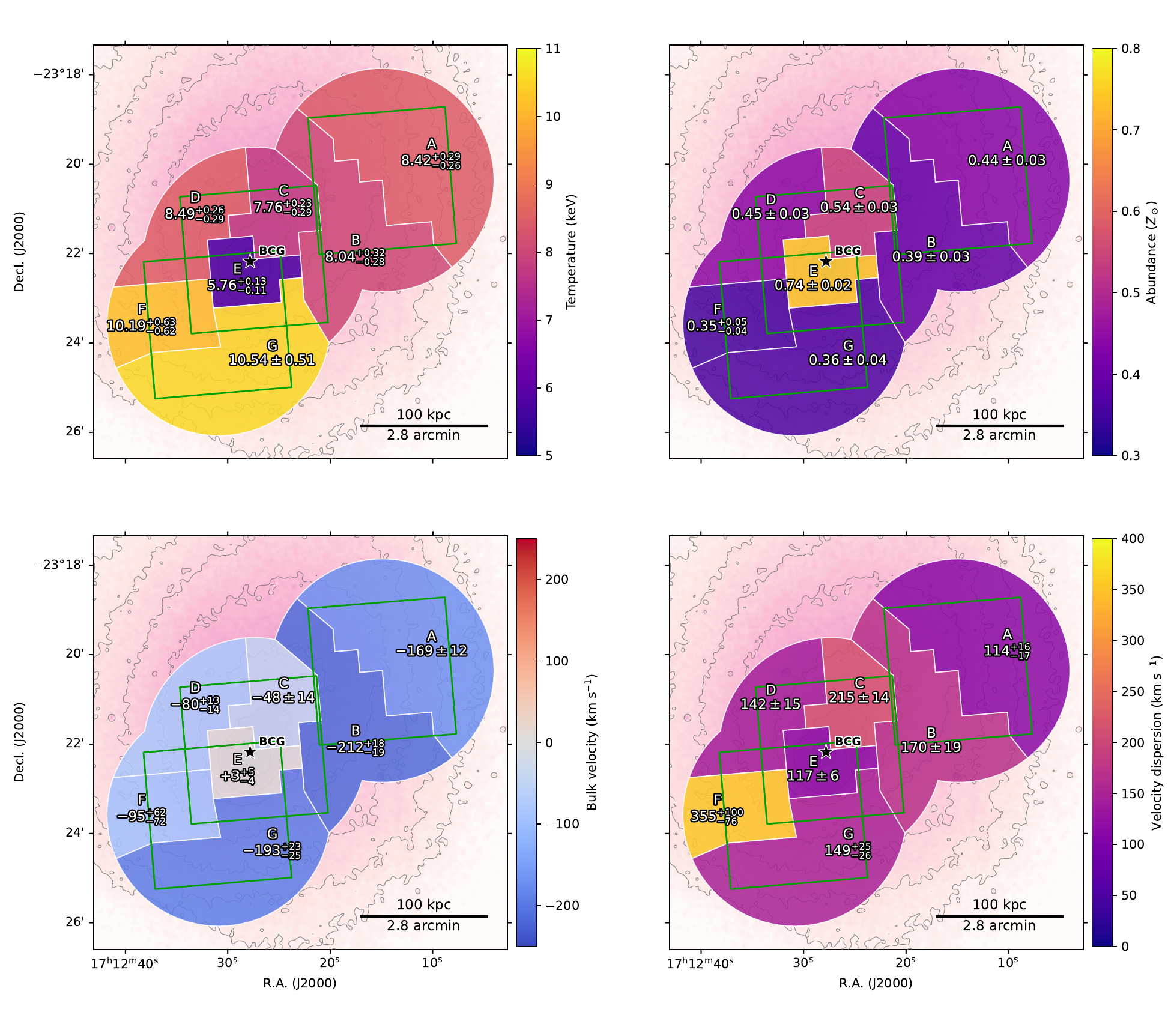}
 \end{center}
\caption{Maps of the best-fitting parameters of the sky regions A--G:
temperature (top left), abundance (top right), bulk velocity relative
to the BCG (bottom left), and velocity dispersion (bottom right). The
values with $1\sigma$ errors are written in each region. In the bulk
velocity map, blue and red indicate approaching and receding gas,
respectively. The grey contours show the Chandra surface brightness,
the green squares show the Resolve fields of view, and the star shows
the BCG.
{Alt text: Four colour-coded maps of the seven regions showing
temperature, abundance, bulk velocity, and velocity dispersion.}
}\label{fig:maps}
\end{figure*}

The best-fitting parameters are summarized in table~\ref{tab:result}
and figure~\ref{fig:maps}. The C-statistic is 104950.6 for 123883
degrees of freedom. Figure~\ref{fig:spec} shows the broad-band
spectra of regions a and b and the spectra of all the detector
regions around the Fe K lines, together with the contributions from
the sky regions. The prominent Fe~\emissiontype{XXV} He$\alpha$ and
Fe~\emissiontype{XXVI} Ly$\alpha$ lines determine the temperatures,
velocities, and velocity dispersions.

\begin{table*}
  \tbl{Best-fitting parameters of the seven sky regions.$^{*}$}{%
  \begin{tabular}[t]{lcccccc}
      \hline
      Region & Location & $kT$ & $Z$ & $v_{\rm bulk}$$^{\dag}$ & $\sigma_v$ & $P_{\rm NT}/P_{\rm tot}$$^{\ddag}$ \\
             &          & (keV) & ($Z_\odot$) & (km~s$^{-1}$) & (km~s$^{-1}$) & (\%) \\
      \hline\noalign{\vskip2pt}
      A & North-west (outer) & $8.42^{+0.29}_{-0.26}$ & $0.436 \pm 0.027$ & $-169 \pm 12$ & $114^{+16}_{-17}$ & $1.0 \pm 0.3$ \\[3pt]
      B & West & $8.04^{+0.32}_{-0.28}$ & $0.391^{+0.029}_{-0.028}$ & $-212^{+18}_{-19}$ & $170 \pm 19$ & $2.2 \pm 0.5$ \\[3pt]
      C & North & $7.76^{+0.23}_{-0.29}$ & $0.540^{+0.030}_{-0.032}$ & $-48 \pm 14$ & $215 \pm 14$ & $3.6^{+0.5}_{-0.4}$ \\[3pt]
      D & North-east & $8.49^{+0.26}_{-0.29}$ & $0.445 \pm 0.030$ & $-80^{+13}_{-14}$ & $142 \pm 15$ & $1.5 \pm 0.3$ \\[3pt]
      E & Centre (cool core) & $5.76^{+0.13}_{-0.11}$ & $0.742^{+0.024}_{-0.022}$ & $+3^{+5}_{-4}$ & $117 \pm 6$ & $1.5^{+0.2}_{-0.1}$ \\[3pt]
      F & South-east & $10.19^{+0.63}_{-0.62}$ & $0.351^{+0.048}_{-0.045}$ & $-95^{+62}_{-72}$ & $355^{+100}_{-76}$ & $7.2^{+4.1}_{-2.6}$ \\[3pt]
      G & South & $10.54 \pm 0.51$ & $0.363 \pm 0.041$ & $-193^{+23}_{-25}$ & $149^{+25}_{-26}$ & $1.3^{+0.5}_{-0.4}$ \\[3pt]
      \hline
    \end{tabular}}\label{tab:result}
\begin{tabnote}
$^{*}$ C-statistic is 104950.6 for 123883 degrees of freedom. \\
$^{\dag}$ Line-of-sight velocity relative to the BCG ($cz = 8844$~km~s$^{-1}$). The uncertainty in the BCG redshift is not included. \\
$^{\ddag}$ Non-thermal pressure fraction calculated from $\sigma_v$ and $kT$ with equation~(\ref{eq:pnt}).
\end{tabnote}
\end{table*}

\subsection{Thermal structure}\label{sec:thermal}

Region E has the lowest temperature ($kT = 5.76^{+0.13}_{-0.11}$~keV)
and the highest abundance ($Z = 0.742^{+0.024}_{-0.022}\:Z_\odot$),
which reflects the cool core. These values are consistent with those
of the inner region of Paper I ($kT = 5.8 \pm 0.2$~keV and $Z = 0.75
\pm 0.03\:Z_\odot$). The surrounding regions A--D have $kT \sim
7.8$--8.5~keV and $Z \sim 0.39$--0.54~$Z_\odot$. Among them, region
C has a higher abundance ($Z = 0.540^{+0.030}_{-0.032}\:Z_\odot$) than
regions A, B, and D at similar or larger distances ($Z = 0.39$--0.45
$Z_\odot$), and its temperature is slightly lower. This region
corresponds to the low-entropy gas extending north of the core in the
entropy map of \citet{2016MNRAS.460.2752W}.

Regions F and G, which lie outside the southern cold front
\citep{2016MNRAS.460.2752W}, are the hottest ($kT \sim 10.2$--10.5~keV).
Because these regions receive a substantial fraction of photons from
the bright region E, we examined whether the high temperatures are
determined by the lines or by the shape of the continuum. We refitted
the spectra only in the observed 6.3--6.9~keV band, fixing the
parameters of regions A--E at the best-fitting values. In this narrow
band, the temperature is determined mainly by the intensity ratio of
the Fe~\emissiontype{XXVI} Ly$\alpha$ to Fe~\emissiontype{XXV}
He$\alpha$ lines. The resulting temperatures are
$13.7^{+2.2}_{-1.8}$~keV for F and $11.0^{+1.0}_{-0.8}$~keV for G,
and fixing them at 8.5~keV, the typical temperature of regions A--D,
increases the C-statistic by 17.7 and 13.4, respectively. Thus, the
line ratios support the high temperatures of regions F and G. While the
spectrum of region E is well reproduced by a single-temperature model,
the coexistence of cooler and hotter gas along the line of sight
cannot be ruled out. A possible hotter component may account for part
of the excess Ly$\alpha$ emission in regions F and G.

\subsection{Velocity structure}\label{sec:velocity}

The most striking feature is the velocity structure
(figure~\ref{fig:maps}, bottom left). The cool core in region E is at rest with
respect to the BCG ($v_{\rm bulk} = +3 \pm 5$~km~s$^{-1}$), as in
Paper I. In contrast, the gas in all the other regions is
blueshifted. The blueshift increases with the distance from the
centre: $v_{\rm bulk} \sim -50$ to $-80$~km~s$^{-1}$ at
$\sim 50$--60~kpc (regions C and D), and $\sim -170$ to
$-210$~km~s$^{-1}$ at $\gtrsim 85$~kpc in the west, north-west, and
south (regions A, B, and G). Region F has a moderate blueshift
($-95^{+62}_{-72}$~km~s$^{-1}$) but with a large error. No region is
redshifted with respect to the BCG. Since the mean redshift of the
member galaxies is $z = 0.0296 \pm 0.0003$ \citep{2015A&A...583A.124D}, the
BCG is nearly at rest in the cluster, and the outer ICM is
approaching us also with respect to the cluster as a whole, although
the uncertainty of the mean velocity of the galaxies
($\sim 90$~km~s$^{-1}$, corresponding to the redshift error of $\pm 0.0003$;
\cite{2015A&A...583A.124D}) is not small.

The velocity dispersion of region E ($\sigma_v = 117 \pm
6$~km~s$^{-1}$) is consistent with that of the inner region of Paper
I ($115 \pm 7$~km~s$^{-1}$). Regions A, B, D, and G have $\sigma_v
\sim 110$--170~km~s$^{-1}$. Region C has a larger dispersion
($215 \pm 14$~km~s$^{-1}$), and region F has the largest dispersion
($355^{+100}_{-76}$~km~s$^{-1}$). Assuming that $\sigma_v$ represents
isotropic turbulence, the non-thermal pressure fraction is
\begin{equation}\label{eq:pnt}
 \frac{P_{\rm NT}}{P_{\rm tot}} = \frac{{\cal M}_{\rm 3D}^2}{{\cal M}_{\rm 3D}^2 + 3/\gamma} ,
\end{equation}
where ${\cal M}_{\rm 3D} = \sqrt{3}\,\sigma_v/c_s$ is the
three-dimensional Mach number, $c_s$ is the sound speed, and $\gamma =
5/3$ (e.g., \cite{2019A&A...621A..40E}). The fraction is only $\sim
1$--4\% except for region F (table~\ref{tab:result}). The Mach
numbers of the bulk motions, $|v_{\rm bulk}|/c_s$, are also small
($\lesssim 0.15$).

\subsection{Robustness of the velocities}\label{sec:robust}

The bulk velocities could be affected by systematic differences in
the energy scale among the observations. To check this, we refitted
the spectra, allowing the redshift of the same sky region to differ
among the observations that see it.
The velocity of region E is the same for the Cen and SE pointings
($+2.4^{+6.0}_{-5.2}$ and $+2.5^{+9.3}_{-8.5}$~km~s$^{-1}$), and the
velocities of region A obtained from NW1--NW3, which observed the same
sky with the same pixels, agree within $2\sigma$. Therefore, the
difference in the energy scale among the observations is not
significant, and we estimate it to be $\lesssim 10$~km~s$^{-1}$
between the Cen and SE pointings. The strong blueshifts of regions B
and G are seen in all the pointings that cover them. We note that
the improvement of the fit by this splitting ($\Delta C = 21.5$ for 7
additional parameters) comes mostly from regions B and D. This
suggests velocity gradients within these regions; for example, the
south-eastern part of region D observed with the SE pointing has
$v_{\rm bulk} = +16^{+45}_{-40}$~km~s$^{-1}$, while the northern part
observed with the Cen pointing has $-90^{+13}_{-14}$~km~s$^{-1}$.
Because the parts are smaller than the PSF, we do not discuss them
further.

Our results are consistent with those of \citet{2026arXiv260414292R}, who
analysed the SE pointing alone. After converting their velocities,
which are measured relative to the mean redshift of the galaxies, to
those relative to the BCG, their core and wake regions have
$v_{\rm bulk} \sim -8$ and $\sim -90$~km~s$^{-1}$, respectively,
in agreement with our regions E and F. We also confirmed that their
south-western part of the wake ($\sim -150$~km~s$^{-1}$) and north-eastern part
($\sim -10$~km~s$^{-1}$) agree with the SE parts of our
regions G and D, respectively.

\section{Discussion}\label{sec:discussion}

\subsection{Sloshing along the line of sight}\label{sec:los}

The velocity map (figure~\ref{fig:maps}, bottom left) shows that the ICM around
the core is moving towards us, while the core gas stays at rest with
respect to the BCG. The blueshift is found on both the north-western
side and the south-eastern side of the core. It cannot be explained by
the updraft beneath the radio bubble alone \citep{2026arXiv260414292R},
because the bubble is located only on the south-eastern side
\citep{2020ApJ...891....1G}. The most natural interpretation is that the
ICM outside the core is sloshing with a large velocity component along
the line of sight. This also explains why the bulk velocity of the
outer region in Paper I was moderate ($-104 \pm 7$~km~s$^{-1}$),
since that region covered intermediate radii.

The amplitude of the sloshing can be estimated from the
Brunt--V\"ais\"al\"a frequency $N$ of the ICM, which we derived from
the deprojected Chandra profiles assuming hydrostatic equilibrium
(Appendix~\ref{app:bv}). We obtain $N \sim
7$~km~s$^{-1}$~kpc$^{-1}$ at $r \sim 90$~kpc.
If the gas at this radius oscillates with a velocity amplitude of
$\sim 200$~km~s$^{-1}$, the displacement amplitude is $v/N \sim
30$~kpc. This is comparable to the offset of $\sim 38$~kpc between the
centroid of the large-scale X-ray emission and the BCG
\citep{2016MNRAS.460.2752W}, although the offset is measured in the plane of
the sky. Thus, the observed velocities are consistent with sloshing
of the ICM on a scale of several tens of kiloparsecs.

Why does the core not move with the surrounding gas? The gas in the
core is tightly bound to the bottom of the potential well, where
the restoring force is strong. We consider the core gas with a radius
$R$ and a mean density $\rho_{\rm core}$ surrounded by the ICM with a
density $\rho_{\rm amb}$ flowing at a relative velocity $V$. The ram
pressure gives the core gas an acceleration of
\begin{equation}\label{eq:aram}
 a \simeq \frac{\rho_{\rm amb} V^2 \pi R^2}{M_{\rm core}}
   = \frac{3}{4}\,\frac{\rho_{\rm amb}}{\rho_{\rm core}}\,\frac{V^2}{R} ,
\end{equation}
where $M_{\rm core} = (4\pi/3) R^3 \rho_{\rm core}$. The displacement
of the core gas from the potential minimum, $x$, follows
$\ddot{x} = a - N^2 x$, where the buoyancy works as the restoring
force. If the acceleration starts suddenly, the core gas oscillates,
and the maximum velocity is
\begin{equation}\label{eq:vmax}
 v_{\rm max} = \frac{a}{N} .
\end{equation}
For Ophiuchus, we adopt $R = 30$~kpc, $\rho_{\rm amb}/\rho_{\rm core}
\sim 0.57$ (the mean electron densities of $\sim
0.024$~cm$^{-3}$ within 30~kpc and $\sim 0.014$~cm$^{-3}$ at 45~kpc $(= 1.5R)$;
\cite{2016MNRAS.460.2752W}), and $N \sim 14$~km~s$^{-1}$~kpc$^{-1}$ at
30~kpc (Appendix~\ref{app:bv}). For $V = 200$~km~s$^{-1}$, which is the line-of-sight velocity
of the outer ICM, we obtain $a \sim 1.9 \times
10^{-9}$~cm~s$^{-2}$ and $v_{\rm max} \sim 40$~km~s$^{-1}$, and
the displacement $a/N^2$ is only $\sim 3$~kpc. Even for $V =
300$~km~s$^{-1}$, $v_{\rm max} \sim 90$~km~s$^{-1}$. Since the
emission of region E is dominated by the inner part of the core,
where $N$ is larger (e.g., $N \sim 34$~km~s$^{-1}$~kpc$^{-1}$ at
10~kpc), the expected velocity of the core gas is even
smaller. Therefore, the ram pressure of the outer flow can move the
core gas by at most several tens of kilometres per second, which is consistent
with the small velocity of region E. The core is left behind at the
bottom of the potential well, while the less bound gas outside
sloshes. In this picture, the ``turning point'' suggested in Paper I
is not required.

\subsection{Comparison with the Centaurus cluster}\label{sec:cen}

The situation in Ophiuchus is quite different from that in the
Centaurus cluster, where the gas in the sloshing core itself moves at
130--310~km~s$^{-1}$ relative to the BCG \citep{2025Natur.638..365X}. The
structure of the cores is similar: applying the method of
Appendix~\ref{app:bv} to the profiles of Centaurus
\citep{2025Natur.638..365X}, we estimate $N \sim
17$~km~s$^{-1}$~kpc$^{-1}$ at $r \sim 20$~kpc and $\rho_{\rm
amb}/\rho_{\rm core} \sim 0.4$. Applying
equations~(\ref{eq:aram}) and (\ref{eq:vmax}) with $R = 20$~kpc, the
core gas reaches $v_{\rm max} \sim 220$~km~s$^{-1}$ only if the
relative velocity of the surrounding ICM is $V \sim
500$~km~s$^{-1}$, whereas $V = 300$~km~s$^{-1}$ gives only $v_{\rm
max} \sim 80$~km~s$^{-1}$. Thus, if the core gas is moved by ram
pressure, the ram pressure on the core in Ophiuchus must be much
smaller than that in Centaurus, and the sloshing in Centaurus must be
much stronger. Hydrodynamic simulations show that sloshing can make
the cooler gas in the core move faster than the surrounding hotter gas
\citep{2026ApJ..1008..169F}, as observed in some clusters with XRISM
\citep{2026ApJ...998..160M,2026ApJ..1008..246M,2026ApJ...998..210X}.
In Ophiuchus, by contrast, the cool core gas is at rest, which
indicates that the core is not moving relative to the BCG in terms of
the line-of-sight velocity, although a displacement along the line of
sight cannot be excluded.

In Centaurus, there is another possible driver. The BCG, NGC~4696, is
moving at $\sim -110$~km~s$^{-1}$ with respect to the main subcluster
Cen~30 along the line of sight \citep{2025Natur.638..365X}, which suggests
that the BCG oscillates in the cluster potential. In the frame of the
oscillating BCG, the core gas feels the pressure gradient of the
ambient ICM, which does not follow the BCG. The equation of motion of
the core gas relative to the BCG becomes
\begin{equation}\label{eq:bcg}
 \ddot{x} = -N^2 x - \frac{\rho_{\rm amb}}{\rho_{\rm core}}\,A(t) ,
\end{equation}
where $A(t)$ is the acceleration of the BCG. This is the buoyancy force
in the accelerating frame: a collisionless BCG falls with the full
gravitational acceleration, whereas the core gas falls more slowly
because of the pressure of the ambient gas, and is left behind. For a
BCG oscillating harmonically with a velocity amplitude $V_{\rm B}$ and
a frequency $\Omega_{\rm cl}$, the amplitude of $A$ is $\Omega_{\rm cl}
V_{\rm B}$, and the core gas is driven with an amplitude of $a_{\rm B} =
(\rho_{\rm amb}/\rho_{\rm core})\,\Omega_{\rm cl} V_{\rm B}$. We take
$V_{\rm B} \sim 110$~km~s$^{-1}$, which is the line-of-sight component;
since the response of the gas is also along the same axis, it is
directly compared with the observed line-of-sight velocity. For
$\Omega_{\rm cl}$, we adopt the angular frequency of Centaurus at $r =
30$--40~kpc, $\Omega \sim 15$--20~km~s$^{-1}$~kpc$^{-1}$, which we
derived from the hydrostatic mass profile (Appendix~\ref{app:bv}) at
radii where the contribution of the BCG to the mass is expected to be
subdominant. These give $a_{\rm B} \sim (2$--$3) \times 10^{-9}$~cm~s$^{-2}$, which is
about half of the acceleration by the ram pressure of a
300~km~s$^{-1}$ flow ($\sim 4 \times 10^{-9}$~cm~s$^{-2}$). Because the
driving is periodic, however, the response can be amplified if
$\Omega_{\rm cl}$ is close to $N$, which is roughly the case at
20--40~kpc in Centaurus. For $A(t) \propto \cos \Omega_{\rm cl} t$ and
$\Omega_{\rm cl} = N$, the solution of equation~(\ref{eq:bcg}) starting
from rest is $x = (a_{\rm B} t/2N) \sin N t$, so that the velocity amplitude
grows linearly with time as $a_{\rm B} t/2$. After one oscillation period, $T =
2\pi/N \sim 0.36$~Gyr, the velocity amplitude reaches $a_{\rm B} T/2 = \pi a_{\rm B}/N
\sim 120$--170~km~s$^{-1}$, which is comparable to the lower end of the
observed velocities. Thus, the oscillation of the BCG may contribute to
the large velocities of the core gas in Centaurus, although the result
depends on how close $\Omega_{\rm cl}$ is to $N$, which is uncertain.

In Ophiuchus, by contrast, the BCG is nearly at rest in the cluster:
the difference between the velocity of the BCG and the mean velocity
of the galaxies is $47 \pm 97$~km~s$^{-1}$ \citep{2015A&A...583A.124D}. With
equation~(\ref{eq:bcg}), the small velocity of region E also limits
the oscillation of the BCG along the line of sight. If the BCG
oscillates as $A(t) = -\Omega_{\rm cl}^2 d \cos \Omega_{\rm cl} t$ with
a displacement amplitude $d$ ($V_{\rm B} = \Omega_{\rm cl} d$), we
assume a solution of the form $x = C \cos \Omega_{\rm cl} t$.
Substituting it into equation~(\ref{eq:bcg}), we obtain $(N^2 -
\Omega_{\rm cl}^2)\,C = (\rho_{\rm amb}/\rho_{\rm core})\,\Omega_{\rm
cl}^2 d$. Thus, the core
gas oscillates with a velocity amplitude $U = \Omega_{\rm cl} C = F
V_{\rm B}$, where
\begin{equation}\label{eq:F}
 F = \frac{\rho_{\rm amb}}{\rho_{\rm core}}\,
     \frac{\Omega_{\rm cl}^2}{N^2 - \Omega_{\rm cl}^2} .
\end{equation}
We observe the core at an unknown phase of the oscillation. Assuming
that the phase is random, the line-of-sight velocity is $U |\sin
\phi|$ with $\phi$ uniformly distributed, and the probability that
$|v_{\rm bulk}|$ is smaller than $u$ is $(2/\pi) \arcsin (u/U)$; this
is the fraction of $0 \leq \phi < 2\pi$ in which $|\sin \phi| < u/U$,
which consists of four intervals of width $\arcsin (u/U)$ around
$\phi = 0$ and $\pi$. For
$U = 100$~km~s$^{-1}$, the probability of observing $|v_{\rm bulk}| <
20$~km~s$^{-1}$ (including systematic errors) by chance is $\sim 13\%$.
We therefore adopt $U \lesssim 100$~km~s$^{-1}$. For example, if
$\Omega_{\rm cl}/N \sim 0.7$, $F \sim 0.55$ and the velocity amplitude
of the BCG is limited to $V_{\rm B} \lesssim 200$~km~s$^{-1}$, and the
limit becomes tighter closer to resonance.
It is therefore unlikely that the BCG drives the motion of the core
gas in Ophiuchus. The difference between the two clusters reflects
the strength of the driving rather than the structure of the cores.

\subsection{Stripping of the core gas}\label{sec:stripping}

Region C, north of the core, has a higher abundance and a larger
velocity dispersion than the other regions outside the core
(table~\ref{tab:result}). Its bulk velocity ($-48 \pm
14$~km~s$^{-1}$) is intermediate between those of the core and the
outer ICM. These properties suggest that metal-rich gas from the core
is being carried away by the surrounding flow and is mixing with the
ambient ICM. This is consistent with the truncated cool core and the
comet-like morphology indicating that the outer layers of the core
have been stripped \citep{2010MNRAS.405.1624M,2016MNRAS.460.2752W}, with the
northward tongue of the inner cold front, and with the low-entropy gas
north of the core \citep{2016MNRAS.460.2752W}.

Part of the large velocity dispersion of region C may come from the
superposition of gas with different velocities along the line of
sight. If a fraction $f$ of the emission comes from the outer ICM
moving at $-200$~km~s$^{-1}$ and the rest from gas at rest, the mean
velocity of $-48$~km~s$^{-1}$ gives $f \sim 0.25$, and the
velocity dispersion of the mixture is
\begin{equation}
 \sigma^2 = (1-f)\,\sigma_1^2 + f\,\sigma_2^2 + f(1-f)\,\Delta v^2 ,
\end{equation}
where $\sigma_1$ and $\sigma_2$ are the dispersions of the two
components and $\Delta v = 200$~km~s$^{-1}$ is their velocity
difference. The last term corresponds to a broadening of
$\sqrt{f(1-f)}\,\Delta v \sim 90$~km~s$^{-1}$. For $\sigma_1 =
\sigma_2 = 117$~km~s$^{-1}$ (the value of region E), we obtain $\sigma
= (117^2 + 87^2)^{1/2}$~km~s$^{-1}$ $\sim 150$~km~s$^{-1}$, which is
smaller than the observed value.
Thus, additional turbulence, possibly generated by the shear between
the stripped gas and the surrounding ICM, is likely to be present in
region C.

\subsection{Radio bubble and the hot gas in the south}\label{sec:bubble}

Region F covers the wake of the large radio bubble in the south-east
\citep{2020ApJ...891....1G}. \citet{2026arXiv260414292R} found that the velocity
dispersion increases from $135 \pm 10$~km~s$^{-1}$ in the core to
$210 \pm 20$~km~s$^{-1}$ in the wake, and interpreted the increase and
the blueshift as an updraft beneath the rising bubble. The large
velocity dispersion of region F ($355^{+100}_{-76}$~km~s$^{-1}$)
supports their interpretation, although our value is larger than
theirs at the $\sim 1.9\sigma$ level, possibly because of the
different regions. However, as shown in section~\ref{sec:los}, the
blueshift of the ICM is a global feature found also on the side
opposite to the bubble. The updraft is likely superposed on the
large-scale line-of-sight sloshing.

The high temperatures of regions F and G ($kT \sim 10$~keV)
indicate that these regions are filled with the hot ICM outside the
southern cold front. The hot gas may have been brought from larger
radii by the sloshing, or may have been heated by the merger that
triggered the sloshing.

\subsection{Kelvin--Helmholtz instability at the southern cold front}\label{sec:kh}

The outer cold front at $r \sim 43$~kpc lies between region E and
regions F and G \citep{2016MNRAS.460.2752W}. The velocity difference across the
front is $\Delta v \sim 196 \pm 25$~km~s$^{-1}$ between E and G,
and $\sim 98$~km~s$^{-1}$ between E and F. Because of the
projection and the mixing of photons by the PSF, the true shear
velocity along the front is likely larger, so we regard $\Delta v
\sim 200$~km~s$^{-1}$ as a lower limit and discuss the KH
instability at the front. \citet{2016MNRAS.460.2752W} found that the front is
sharp in the south but appears disturbed in the south-east, and
attributed the latter to the KH instability. In the following, we
focus on perturbations with $\lambda \sim 10$~kpc, which is the scale
of the disturbed structures in the south-east \citep{2016MNRAS.460.2752W}.

For two incompressible fluids with densities $\rho_1$ and $\rho_2$
and a velocity difference $\Delta v$, the growth rate of the KH
instability with a wavenumber $k = 2\pi/\lambda$ is
\begin{equation}\label{eq:kh}
 \omega_{\rm KH} = k\,\Delta v\,\frac{\sqrt{\rho_1 \rho_2}}{\rho_1 + \rho_2}
\end{equation}
\citep{1961hhs..book.....C}. For the density jump of $D = \rho_1/\rho_2
= 1.7$ at the front \citep{2016MNRAS.460.2752W}, the growth time
$\omega_{\rm KH}^{-1}$ is $\sim 8$, 16, and 32~Myr for $\lambda =
5$, 10, and 20~kpc, respectively. \citet{2016MNRAS.460.2752W} suggested that the well-developed sloshing
structures in Ophiuchus were initiated by an encounter with a
subcluster more than $\sim 1$~Gyr ago. The growth times are much
shorter than this, so that the instability can develop unless it is
suppressed.

Gravity stabilizes long-wavelength modes because the dense gas is
below the light gas. The modes are unstable if
\begin{equation}\label{eq:khg}
 \Delta v^2 > \frac{g}{k}\left(D - \frac{1}{D}\right)
\end{equation}
\citep{1961hhs..book.....C}, where $g$ is the gravitational acceleration.
For $g = \Omega^2 r \sim (3$--$6) \times 10^{-8}$~cm~s$^{-2}$ at $r \sim
43$~kpc, where we adopted $\Omega \sim 15$--21~km~s$^{-1}$~kpc$^{-1}$
derived in Appendix~\ref{app:bv}, and $\Delta v =
200$~km~s$^{-1}$, modes with $\lambda \lesssim 12$--24~kpc are
unstable.

A magnetic field parallel to the shear flow also suppresses the
instability if $(B_1^2 + B_2^2)/4\pi > \Delta v^2 \rho_1\rho_2 /
(\rho_1 + \rho_2)$, where $B_1$ and $B_2$ are the field strengths on
the dense and light sides of the front, respectively
\citep{1961hhs..book.....C}. Assuming $B_1 = B_2 = B$, $kT \sim 9$~keV,
and $n_e \sim 0.014$~cm$^{-3}$ on the hot side (the ambient density
adopted in Appendix~\ref{app:bv}), the critical field strength is $B
\sim 6.5\:\mu$G for $\Delta v = 200$~km~s$^{-1}$, which corresponds to
a plasma beta of $\beta \sim 230$. Note that the critical $\beta$ does
not depend on the density. Magnetic layers with such strength can be formed along sloshing
cold fronts \citep{2011ApJ...743...16Z}. The sharp southern part of the front
may therefore be protected by an amplified and aligned magnetic layer,
while the field may not be aligned in the south-east. A similar field
strength ($B \gtrsim 5\:\mu$G) has been derived from the velocity jump
across the cold front of Abell~3667 measured with XRISM
\citep{2026ApJ...996L..15O}, where viscosity alone cannot keep the
front sharp \citep{2026ApJ..1013..174F}.

Viscosity damps perturbations at a rate $\nu k^2$, where $\nu$ is the
kinematic viscosity. The Spitzer viscosity is $\nu_{\rm Sp} =
\mu_{\rm Sp}/\rho$ with $\mu_{\rm Sp} \sim 5500\:{\rm g\:cm^{-1}\:s^{-1}}
(T/10^8\:{\rm K})^{5/2} (\ln \Lambda/40)^{-1}$
\citep{1962pfig.book.....S,1988xrec.book.....S}, which gives $\nu_{\rm Sp}
\sim 2 \times 10^{29}$~cm$^2$~s$^{-1}$ for $T \sim 1.0 \times
10^8$~K ($kT \sim 9$~keV), $\ln \Lambda = 40$, and $n_e \sim
0.014$~cm$^{-3}$. A
mode grows if $\nu k^2 < \omega_{\rm KH}$, that is, $\nu <
[\sqrt{\rho_1\rho_2}/(\rho_1+\rho_2)]\,\Delta v\,\lambda/2\pi$. The
Spitzer viscosity would thus suppress all the modes with $\lambda
\lesssim 50$~kpc. For the KH instability to grow at $\lambda \sim
10$~kpc, the viscosity must be reduced to
$\lesssim 0.2\,\nu_{\rm Sp}$, and to $\lesssim 0.1\,\nu_{\rm Sp}$ for
$\lambda \sim 5$~kpc. Since $\Delta v$ is a
lower limit, these are conservative upper limits. They are comparable
to the constraints obtained from the cold fronts in the Virgo cluster
\citep{2013ApJ...764...60R} and Abell~2319 \citep{2021MNRAS.504.2800I}
and from the density fluctuations in the Coma cluster
\citep{2019NatAs...3..832Z}, and are consistent with the kinematic upper
limit on the viscosity obtained from the shear layer at the cold front
of Abell~3667 with XRISM \citep{2026ApJ..1013..174F}. We note that the limits apply to an isotropic
viscosity; for an anisotropic (Braginskii) viscosity, the damping
depends on the field geometry \citep{2015ApJ...798...90Z}. This is the first
time that the shear velocity measured directly with an X-ray
microcalorimeter has been used to examine the stability of the cold
fronts in Ophiuchus. Future observations with better spatial
resolution will allow us to measure the shear at the front more
precisely.

\section{Conclusions}\label{sec:conclusion}

We have analysed XRISM Resolve observations of the Ophiuchus cluster
at three pointings covering the cool core and the surrounding ICM out
to $\sim 160$~kpc. Fitting the spectra of seven regions simultaneously
with the SSM effect taken into account, we found the following.

\begin{enumerate}
\item The cool core (region E; $kT = 5.76^{+0.13}_{-0.11}$~keV, $Z =
0.742^{+0.024}_{-0.022}\:Z_\odot$) is at rest with respect to the BCG
($v_{\rm bulk} = +3 \pm 5$~km~s$^{-1}$), confirming Paper I.

\item The ICM in all the surrounding regions is blueshifted, and the
blueshift increases outward, reaching $\sim -170$ to
$-210$~km~s$^{-1}$ at $\gtrsim 85$~kpc in the west and south. The
results are robust against the energy-scale differences among the
observations.

\item The velocity structure indicates that the ICM outside the core
is sloshing along the line of sight. The ram pressure of the outer
flow can move the core gas by only several tens of kilometres per second, so the
core is left behind at the bottom of the potential well.

\item Unlike in the Centaurus cluster, the core gas in Ophiuchus does
not move. The ram pressure on the core is weaker, and the nearly
stationary BCG cannot drive the core gas, whereas in Centaurus the
oscillation of the BCG may contribute to the motion of the core.

\item Region C, north of the core, has a higher abundance and a larger
velocity dispersion, suggesting that core gas is being stripped and
mixed with the ambient ICM.

\item Region F has the largest velocity dispersion
($355^{+100}_{-76}$~km~s$^{-1}$), consistent with the updraft in the
wake of the radio bubble \citep{2026arXiv260414292R}, superposed on the
large-scale sloshing. Regions F and G, outside the southern cold
front, are hot ($kT \sim 10$~keV).

\item The velocity difference of $\sim 200$~km~s$^{-1}$ across the
southern cold front implies KH growth times of $\sim 10$~Myr at
$\lambda \sim 5$--10~kpc. The disturbed appearance of the front
requires an isotropic viscosity of $\lesssim 0.2$ times the Spitzer
value and the absence of a strong aligned magnetic layer
($\beta \lesssim 230$) in the south-east.
\end{enumerate}

\begin{ack}
We thank the XRISM team for operating the satellite and for their
support in the data processing. 
\end{ack}

\section*{Funding}
This work was supported by JSPS KAKENHI grant Nos.\ 23H04899
and 25H00672 (Y.~Fujita). 

\section*{Data availability}
The XRISM data used in this article are available from the High
Energy Astrophysics Science Archive Research Center (HEASARC) and the
Data ARchives and Transmission System (DARTS) at ISAS/JAXA.

\appendix

\section{Pixel-by-pixel maps}\label{app:pixmap}

\begin{figure*}
 \begin{center}
  \includegraphics[width=15cm]{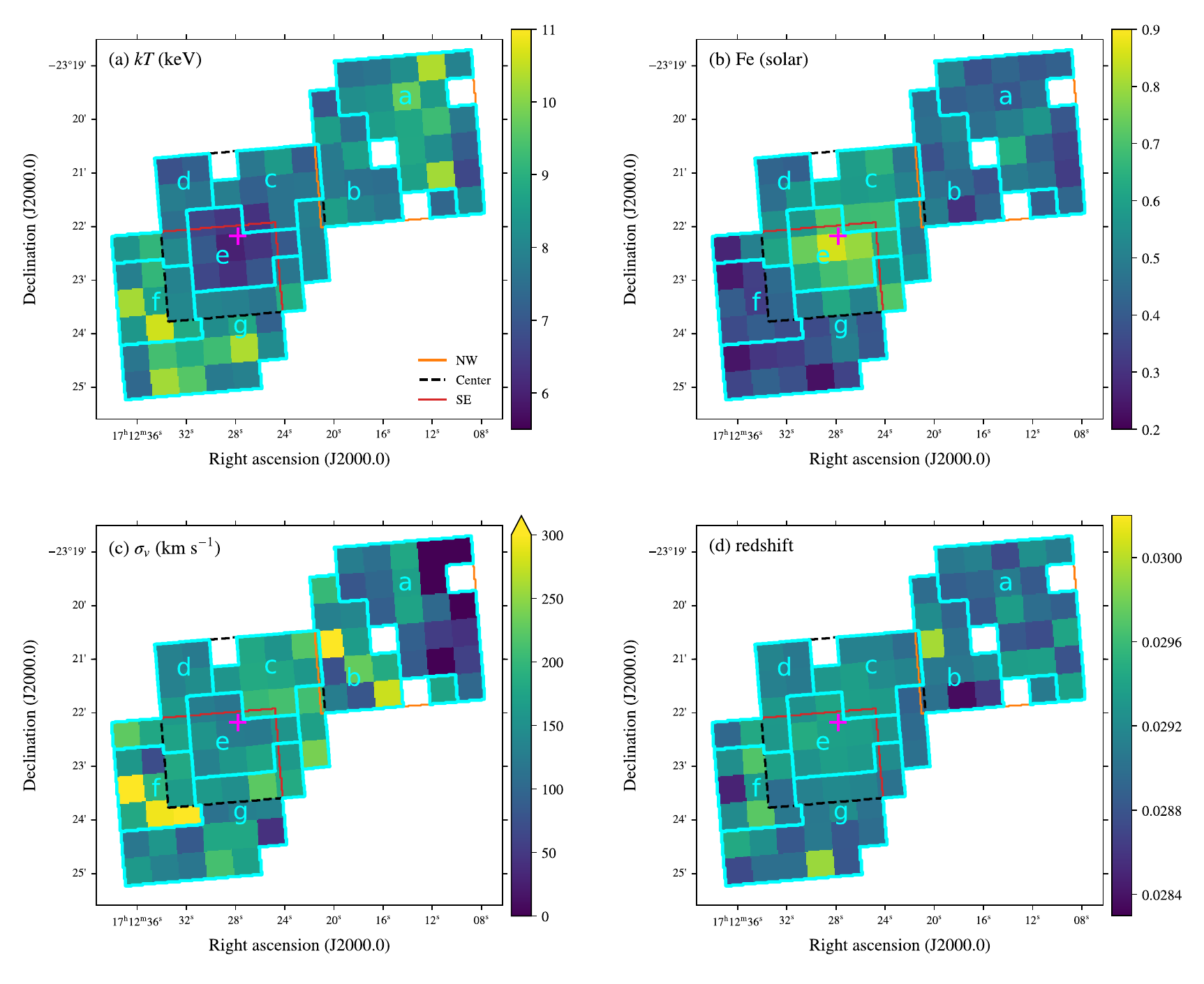}
 \end{center}
\caption{Pixel-by-pixel maps of (a) temperature, (b) Fe abundance,
(c) velocity dispersion, and (d) redshift obtained with Resolve. The
cyan lines show the boundaries of the detector regions a--g. The
orange solid, black dashed, and red lines show the fields of view of
the NW, Cen (Centre), and SE pointings, respectively, and the magenta
cross shows the BCG. Blank pixels are not used. Where the
pointings overlap, the pixels of the Cen pointing are shown on top.
{Alt text: Four maps of square detector pixels from three overlapping
pointings, colour-coded by temperature, iron abundance, velocity
dispersion, and redshift, with the seven detector regions outlined.}
}\label{fig:pixmap}
\end{figure*}

Figure~\ref{fig:pixmap} shows the maps of the temperature, Fe
abundance, velocity dispersion, and redshift obtained by fitting the
spectrum of each Resolve pixel of the three pointings with a single
\texttt{bapec} model, in the same way as figure~2 of Paper I. The SSM
effect is not taken into account in these maps. We used them to group
the pixels into the detector regions a--g (section~\ref{sec:regions}).

\section{Brunt--V\"ais\"al\"a frequency and density ratio}\label{app:bv}

We derived the quantities used in section~\ref{sec:discussion} from the
deprojected electron density $n_e(r)$ and temperature $T(r)$. For
Ophiuchus, we averaged the profiles in the five directions of
\citet{2016MNRAS.460.2752W} and fitted $\ln n_e$ and $\ln kT$ with fourth-order
polynomials of $\ln r$. For Centaurus, we used the profiles of
\citet{2025Natur.638..365X} and third-order polynomials. The logarithmic
derivatives were obtained analytically from the fitted functions.

Assuming hydrostatic equilibrium, the gravitational acceleration and
the corresponding angular frequency are
\begin{equation}
 g(r) = \frac{kT}{\mu m_p r}\left(-\frac{d\ln n_e}{d\ln r}
 - \frac{d\ln T}{d\ln r}\right) , \quad
 \Omega(r) = \sqrt{\frac{g}{r}} ,
\end{equation}
where $\mu = 0.6$ is the mean molecular weight and $m_p$ is the proton
mass. For an ideal gas with $\gamma = 5/3$, the Brunt--V\"ais\"al\"a
frequency is
\begin{equation}
 N^2 = \frac{g}{\gamma}\frac{d\ln K}{dr}
     = \frac{\Omega^2}{\gamma}\frac{d\ln K}{d\ln r} , \quad
 \frac{d\ln K}{d\ln r} = \frac{d\ln T}{d\ln r}
 - \frac{2}{3}\frac{d\ln n_e}{d\ln r} ,
\end{equation}
where $K = kT n_e^{-2/3}$ is the entropy. For Ophiuchus, we obtain
$d\ln K/d\ln r \sim 0.79$, $\Omega \sim 21$~km~s$^{-1}$~kpc$^{-1}$,
and $N \sim 14$~km~s$^{-1}$~kpc$^{-1}$ at $r = 30$~kpc, and $N
\sim 34$~km~s$^{-1}$~kpc$^{-1}$ at $r = 10$~kpc. For Centaurus, we
obtain $\Omega \sim 24$~km~s$^{-1}$~kpc$^{-1}$ and $N \sim
17$~km~s$^{-1}$~kpc$^{-1}$ at $r = 20$~kpc.

The mean density of the core, $\rho_{\rm core}$, is the gas mass within
$R$ divided by $4\pi R^3/3$, where the gas mass is obtained by
integrating the fitted $n_e(r)$. For the ambient density, we adopted
$\rho_{\rm amb} = \rho(1.5R)$. For Ophiuchus with $R = 30$~kpc, the
gas mass is $7.9 \times 10^{10}\:M_\odot$, and the mean and ambient
densities correspond to $n_e \sim 0.024$ and $0.014$~cm$^{-3}$,
respectively, giving $\rho_{\rm amb}/\rho_{\rm core} \sim 0.57$. The
ratio hardly changes for $R = 20$~kpc ($\sim 0.56$), and is
consistent with the density jumps at the cold fronts (1.7--2.0;
\cite{2016MNRAS.460.2752W}). For Centaurus with $R = 20$~kpc, we obtain $n_e
\sim 0.014$ and $\sim 0.006$~cm$^{-3}$, and thus a ratio of
$\sim 0.4$.

These estimates are approximate. The logarithmic derivatives have
uncertainties of 20--30\%, and the assumption of hydrostatic
equilibrium is only approximate in sloshing cores. Moreover, $N$
applies to a small fluid element in a continuously stratified
atmosphere, whereas the density ratio treats the core as a discrete
blob. For such a blob displaced by $x$, gravity gives a restoring
force $\Omega^2 x$ per unit mass, which is reduced by the buoyancy
$(\rho_{\rm amb}/\rho_{\rm core})\,\Omega^2 x$. The effective frequency
is thus $(1 - \rho_{\rm amb}/\rho_{\rm core})^{1/2}\,\Omega \sim
0.66\,\Omega$ for Ophiuchus and $\sim 0.77\,\Omega$ for Centaurus, which
are close to $N/\Omega \sim 0.69$ and 0.73, respectively. Since the
velocity of the core gas estimated in section~\ref{sec:discussion} is
inversely proportional to the restoring frequency (e.g.,
equation~\ref{eq:vmax}), using the effective frequency instead of $N$
changes the estimated velocities by only $\lesssim 5\%$. Our
conclusions therefore do not depend on the choice between the two
descriptions.

\end{document}